\documentclass[12pt,letterpaper]{article} % 1. 自动切换为美式 Letter 纸张
\usepackage[margin=1in]{geometry}         % 2. 自动设置完美的 1 英寸页边距
\usepackage{lmodern}
\usepackage{microtype}
\usepackage{authblk}
\usepackage[style=numeric-comp, sorting=none, backend=biber]{biblatex}
\usepackage{graphicx}
\usepackage[section]{placeins}
\usepackage{amsmath, mathtools}
\usepackage{physics, siunitx}
\usepackage[version=4]{mhchem}
\usepackage{xcolor}
\usepackage{enumitem}
\usepackage{setspace}
\title{Single-zone magnetic gradient mesoscopic interferometry for a direct test of the Schrödinger-Newton equation and precision rotation sensing}

\author[1, 2]{Jinyang Li}
\author[2]{Andrew Geraci}
\author[3]{Mahdi Hosseini}
\author[4]{Daisuke Miki}
\author[4]{Yanbei Chen}
\author[2, 3]{Selim Shahriar}
\affil[1]{Department of Chemistry, Physics, and Engineering Studies, Chicago State University, Chicago, Illinois 60628, USA}
\affil[2]{Department of Physics and Astronomy, Northwestern University, Evanston, Illinois 60208, USA}
\affil[3]{Department of Electrical and Computer Engineering, Northwestern University, Evanston, Illinois 60208, USA}
\affil[4]{Walter Burke Institute for Theoretical Physics and Theoretical Astrophysics 350-17, California Institute of Technology, Pasadena, CA 91125, USA}
\date{}                             % 4. 自动生成今天的日期

\begin{document}

\maketitle                                % 5. 核心命令：全自动生成标题、作者、日期

% --- 摘要部分 ---
% 只要写在 abstract 环境里，系统会自动把字号缩小、两边缩进、并自动加粗居中生成“Abstract”字样
\begin{abstract}
A Stern-Gerlach (SG) effect based unbalanced Mach-Zehnder interferometer (MZI) for a mesoscopic diamond particle  containing a single nitrogen-vacancy color-center may be used for a direct test of the Schrödinger-Newton equation (SNE).  However, for the necessary mass scale, the peak diamagnetic force on a diamond becomes comparable to the dipole force on the color-center, making it impossible to construct the standard SG-MZI. Here, we show that this constraint can be overcome by realizing a simpler SG-MZI in an extended single-zone magnetic gradient. We identify experimentally feasible conditions under which the gravitational phase shift predicted by the SNE for a terrestrial version of the SG-MZI would reach a value of the order of 0.01, which can be resolved with  $10^4$  iterations. We also show that for a space-borne version of the SG-MZI, the phase shift can be magnified by a factor of about 42, making it resolvable with only a few iterations.  When the terrestrial version of the SG-MZI is operated in the balanced mode, it can also function as a gyroscope that would enhance the measurement precision by nearly two orders of magnitude upon the best current atom interferometric gyroscope.
\end{abstract}

% --- 正文部分 ---
% 使用 \section{}，系统会自动按顺序编号（1, 2, 3...），自动加粗加大字体，并处理好前后间距
\section{Introduction}

Matter-wave interferometry with mesoscopic particles has emerged as a powerful platform at the interface of quantum mechanics, gravity, and precision measurement. On the fundamental side, interferometers operating with increasingly massive particles provide a direct route toward testing the properties of quantum superposition in the macroscopic regime and potential modifications such as collapse models or semiclassical gravity proposals~\cite{arndt2014testing, bassi2013models, nimmrichter2013macroscopicity}. On the applied side, matter wave interferometers are among the most sensitive probes of inertial effects, enabling high-precision measurements of acceleration, rotation, and gravitational fields~\cite{cronin2009optics, barrett2016dual}.
Several experimental architectures have been developed to realize interference with macroscopic particles. Notably, Talbot-Lau interferometer schemes exploit near-field diffraction to relax coherence requirements~\cite{hornberger2003collisional, gerlich2011quantum}, while free-expansion (far-field) interferometers rely on the overlap of expanding wave packets to produce spatial interference fringes~\cite{cronin2009optics}. Despite their success, these approaches face significant scalability challenges as the particle mass increases. In particular, for heavy particles the intrinsic spatial extent of the wave packet is typically much smaller than the physical size of the particle.  As such, direct observation of spatial interference fringes becomes very difficult~\cite{romero2011quantum}.

Therefore, the Mach-Zehnder interferometer (MZI) stands out as a more suitable configuration for mesoscopic particles. MZIs for atoms have already reached a mature stage~\cite{li2024sensitivity, kovachy2015quantum}. They employ coherent absorption and emission of photons to split atoms into a superposition of two momentum states. However, this method is unfeasible for mesoscopic particles due to the inevitability of incoherent scattering of photons~\cite{romero2011quantum}. An alternative approach is provided by interferometers based on spin-dependent forces, such as the Stern-Gerlach (SG) interferometer. Recent proposals have shown that an MZI implemented via coherent SG splitting and recombination (referred to as SG-MZI) can generate large spatial superpositions of massive particles, offering a promising route to probing the quantum nature of gravity~\cite{bose2017spin, marletto2017gravitationally}. In such schemes, the interferometric paths are separated and recombined using a magnetic gradient. The SG-MZI employing \ce{^{87}Rb} atoms has already been demonstrated~\cite{margalit2021realization}.

Refs.~\cite{hatifi2020revealing, grossardt2024self, grossardt2021dephasing} have proposed to apply an unbalanced SG-MZI to a direct test of the Schrödinger-Newton equation (SNE). The SNE assumes gravity to be classical and represents a non-linear modification of the Schrödinger equation by adding the effect of gravitational self-energy to the Hamiltonian~\cite{penrose1996gravity, diosi1987universal, bahrami2014schrodinger, yang2013macroscopic}. However, for the mass scale needed for such a test, the peak diamagnetic force experienced by the host becomes comparable to or larger than the dipole force used for the SG splitting. Ref.~\cite{hatifi2020revealing} does not account for the effect of the diamagnetic force, nor does it address the stringent limitations imposed by decoherence.  As such, the scheme presented in Ref.~\cite{hatifi2020revealing} has inherent inconsistency, and the interrogation time proposed in Ref.~\cite{hatifi2020revealing} exceeds current experimental capabilities. Although Refs.~\cite{grossardt2024self, grossardt2021dephasing} account for the diamagnetic effect, they have not proposed specific experimental designs.

Here, we show how to construct an SG-MZI while accounting for the large diamagnetic force. Specifically, we show that, in fact, the presence of the diamagnetic force can simplify the design of the SG-MZI, enabling the use of only a single zone for the magnetic gradient. For experimental parameters that are potentially realizable terrestrially, we show that the gravitational phase shift predicted by the SNE can reach a value of the order of 0.01. This phase shift can be resolved with about $10^4$ iterations of the experiment. We also show that a balanced version of such an MZI can be used as a gyroscope that would achieve a measurement precision up to two orders of magnitude higher than what has been achieved to date using conventional atom interferometry.  These results indicate that such an interferometer provides a scalable and versatile route toward both foundational tests of quantum physics and precision metrology in previously inaccessible mass regimes.

A fundamental limitation of the scheme is the maximum decoherence time, which is estimated to be about \SI{10}{s} for a cryogenic apparatus at a temperature of \SI{4}{K}. For a terrestrial implementation of this scheme, one must take into account the effect of free-fall due to gravity. In the main design presented here, we assume a drop height of \SI{1.2}{m}, corresponding to a duration of $\tau = \SI{500}{ms}$ for each SG-MZI sequence (excluding the time for reloading, cooling, and initial state preparation, assumed to be \SI{9.5}{s}, resulting in a total single-shot duration of \SI{10}{s}).  While a much larger drop distance can be realized in principle, the need for cryogenic cooling of the apparatus would make it impractical. 

However, for test of the SNE (but not for rotation sensing) the interaction time for each iteration can be much larger than \SI{500}{ms}, even approaching the decoherence-limited value of \SI{10}{s}, for a space-borne version of the experiment. As we show later, the maximum mass permitted by the SG-MZI based on a single zone of magnetic gradient scales as $\tau^{3/4}$, and the gravitational phase shift is proportional to the square of the mass. Therefore, the expected phase shift for the space-borne version would be magnified by a factor $20^{5/4} \approx 42$, which can be resolved with only a few iterations. Consequently, this scheme would be much more robust to long-term drift of the system.  

Notably, the SNE, as originally formulated and interpreted, can lead to superluminal signaling~\cite{gisin1990weinberg,bahrami2014schrodinger}.  However, subsequent modifications of the formulation and interpretation of the SNE, in the form of the causal-conditional SNE (CC-SNE), have shown that it is possible to eliminate the problem of superluminal signaling~\cite{miki2025role, liu2023semiclassical, miki2026causalschrodingernewtontheoryconserves,kent2005nonlinearity,fedida2026relativisticgravitisationquantumtheory}.  As such, SNE is a potentially viable theory that must be tested experimentally to establish whether gravity behaves classically or not.  Previously, several other proposals have been put forward for testing the SNE using optomechanical oscillators~\cite{yang2013macroscopic, gan2016optomechanical, grossardt2016optomechanical}.   
However, within CC-SNE, experiments that continuously monitor a test mass exhibit weaker and more subtle signatures and become much more challenging than the initial proposals, even though those signatures are still stronger than gravity-induced entanglement~\cite{miki2025role,miki2026linear}. In contrast, under the SG-MZI scheme proposed here, the measurement is carried out only at the end of the evolution of the quantum superposition state. As such, it represents a uniquely well-suited scheme for testing the validity of the CC-SNE.  In this paper, we mean CC-SNE whenever we use the term SNE for brevity. Kaplan and Rajendran~\cite{kaplan2022causal}, as well as Howl et al.~\cite{howl2021non}, both propose the same nonlinear evolution for classical gravity, even though the term SNE was not used. Both theories, when applied to SG-MZI, will lead to the same predictions. 

At the relativistic level, retarded solutions of the linearized Einstein equations describe causal gravitational propagation, while the causal-conditional prescription ensures that measurement-induced updates of the source depend only on records in the causal past. During the interferometric evolution in our scheme, no measurement-induced state updates occur, and the CC-SNE therefore reduces to the conventional SNE. The expectation value of the total stress-energy tensor obeys covariant conservation during this coherent evolution. Thus, no additional measurement-induced stress-energy contribution of the kind discussed in Refs.~\cite{miki2026causalschrodingernewtontheoryconserves,fedida2026relativisticgravitisationquantumtheory} is required to restore conservation during this interval.

\section{Protocol for the Mach-Zehnder interferometer}

\begin{figure}[htb!]
    \centering
    \includegraphics[width=0.4\linewidth]{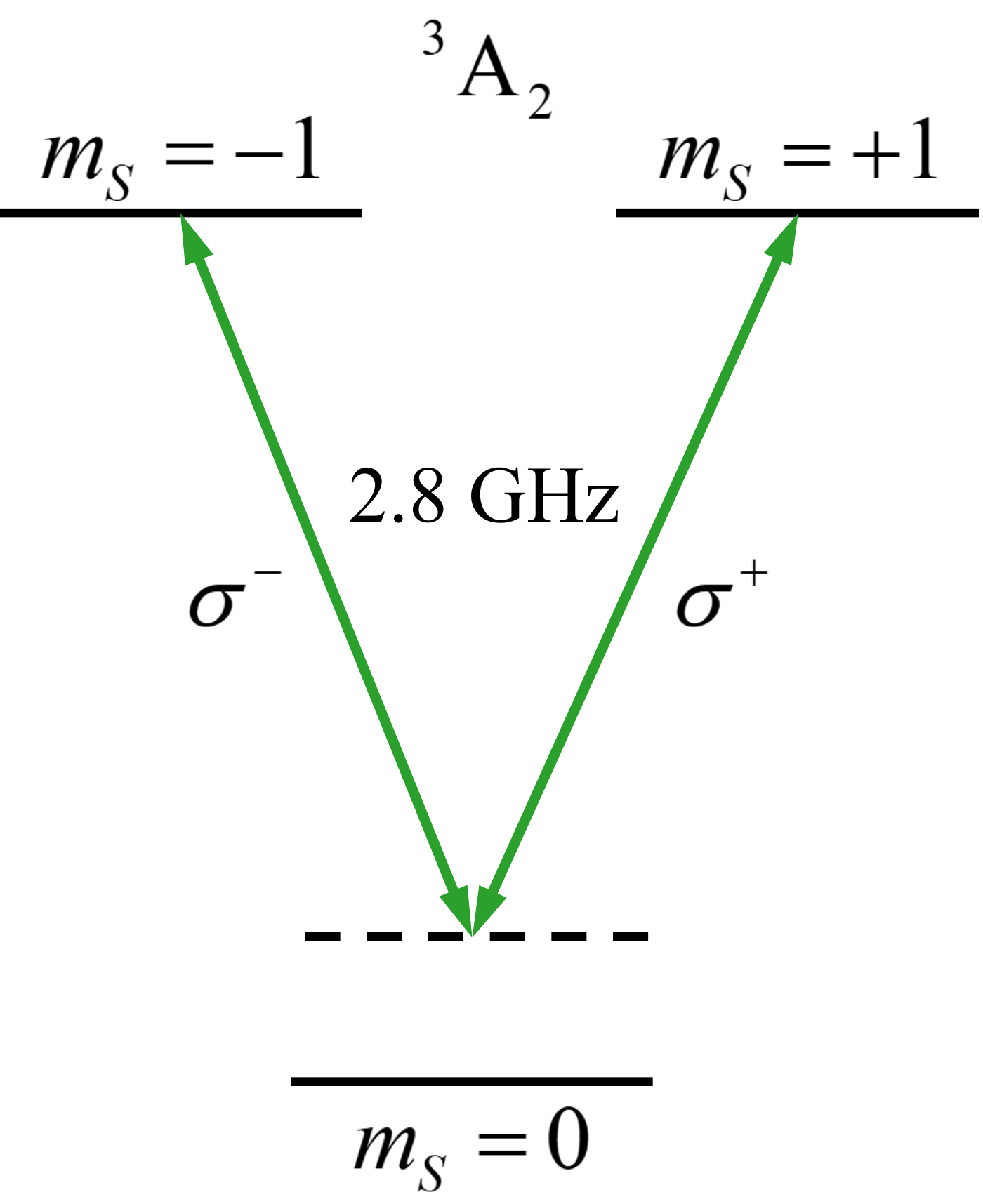}
    \caption{Quantum state structure of the nitrogen-vacancy (NV) center ground state (\ce{^3A2}) at low temperature and in the absence of external magnetic field. The green arrows show the detuned RF fields to be used for causing Raman transitions between the $m_S = -1$ and $m_S = +1$ states. }
    \label{fig:energy levels}
\end{figure}

\begin{figure}[htb!]
    \centering
    \includegraphics[width=0.9\linewidth]{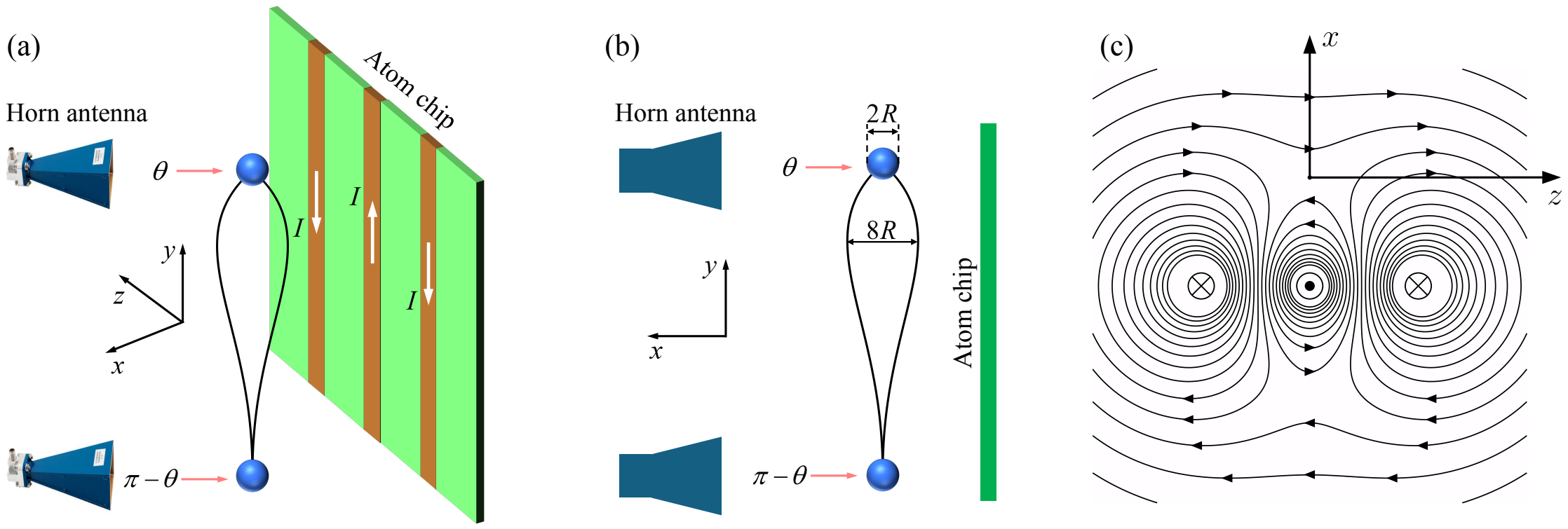}
    \caption{(a) 3D view and (b) side view of the terrestrial experimental configuration of the Mach-Zehnder interferometer (MZI) based on a diamond using Stern-Gerlach splitting. The diamond undergoes a free fall during the interference process. An atom chip is used to generate the magnetic gradient. The horn antennas are used to apply the microwave pulses that drive the transitions of the NV center. (c) Cross-section view of the magnetic field generated by the atom chip. In the MZI plane, the magnetic field is oriented in the $z$ direction. Within a region whose dimensions are much smaller than the wire spacing, the magnetic gradient can be approximated as constant.}
    \label{fig:configuration}
\end{figure}

The proposed MZI based on SG splitting and recombination employs a diamond crystal particle carrying a single nitrogen-vacancy (NV) color center~\cite{givon2025fabrication, frangeskou2018pure,  bar2013solid, yamamoto2026ten}. The quantum state structure of the NV color center ground state (\ce{^3A2}) at low temperature and in the absence of external magnetic fields is shown in Figure\,\ref{fig:energy levels}. Under this condition, the $m_S = +1$ and $m_S = -1$ states are ideally degenerate. However, in practice, imperfections such as strain may cause a small degree of non-degeneracy.  Care must be taken to prepare the diamond crystal in a manner that makes the degree of non-degeneracy negligible~\cite{rathi2026engineering}. The energy gap between the $m_S = 0$ and $m_S = \pm 1$ states corresponds to around \SI{2.87}{GHz}. The magnetic field gradient is generated by an atom chip~\cite{keil2016fifteen}. This proposal adopts the scheme for generating the magnetic field gradient in Ref.~\cite{margalit2021realization}, which is shown in Figure\,\ref{fig:configuration}(a). Under this scheme, three parallel wires are printed on a chip. The direction of the current in the central wire is opposite to that in the other two wires.  For concreteness of analysis, we assume that the particle is spherical.

Apart from the magnetic dipole force on the NV, a magnetic field will impart a diamagnetic force on the host diamond crystal as well. Therefore, the net force acting on the crystal containing an NV center is not simply proportional to the magnetic field gradient. In the MZI plane, the magnetic field is oriented in the $z$ direction, as shown in Figure\,\ref{fig:configuration}(c). Within a small region whose dimensions are much smaller than the wire spacing, the magnetic field gradient can be approximated as constant, which can be expressed as $B = \beta x$, where $\beta$ is the magnetic field gradient. More sophisticated designs can be adopted to suppress higher-order magnetic field components. The classical equation of motion of the center-of-mass of a diamond carrying an NV center can be expressed as
\begin{equation}
    m \ddot{x} = g \mu_B \beta - \frac{\chi m}{\mu_0 \rho} \beta^2 x
    \label{motion}
\end{equation}
where $g \approx 2$ is the $g$-factor for the NV electron spin, $\mu_B$ is the Bohr magneton, $\chi \approx \SI{2.1e-5}{}$ is the absolute value of the magnetic susceptibility of diamond, $m$ is the mass of the diamond, $\mu_0$ is the vacuum magnetic permeability, and $\rho \approx \SI{3510}{kg.m^{-3}}$ is the density of diamond. The first term on the right side is the force acting on the NV color center, and the second term is the force induced by the diamagnetic effect. The characteristic frequency of the oscillation described by Eq.~\eqref{motion} is given by $\omega = \beta \sqrt{\chi / \mu_0 \rho}$. For the initial conditions $x_{t=0} = 0$ and $\dot{x}_{t=0} = 0$, the solution is the harmonic oscillation $x = a (1 - \cos\omega t)$, where the  amplitude is given by
\begin{equation}
    a = \frac{g \mu_B \mu_0 \rho}{\chi m \beta}
    \label{amplitude}
\end{equation}
%Here, the motion of the diamond sphere has been treated classically because the width of its wavepacket is negligible compared to its intrinsic size.  
Since, in absence of gravity, the effective magnetic potential is at most quadratic, 
%Ehrenfest's theorem guarantees the validity of this expression for the expectation values of the position as well as the velocity of the center-of-mass of the diamond sphere.
the Heisenberg operator of the center-of-mass position also satisfies Eq.~\eqref{motion}. 

The steps to implement such an SG-MZI employing a diamond crystal containing a single NV color center shown in Figure\,\ref{fig:configuration}(a) and (b), can be summarized as follows. The whole apparatus, including the diamond, is cooled to \SI{4}{K}. (1) The diamond is loaded into an electrically controlled diamagnetic trap, and its center of mass motion is cooled by optical active feedback cooling~\cite{delic2020cooling}. (2) The electrically controlled diamagnetic trap is turned off after the NV center is optically pumped into the $m_S = 0$ state. (3) A $\sigma^+$-polarized microwave $\pi$ pulse is applied to transfer the NV center to the $m_S = +1$ state. (4) A microwave Raman pulse whose $B$ field is polarized in the vertical ($y$) direction is applied to rotate the NV center to a superposition of the $m_S = -1$ and the $m_S = +1$ state of the form $\cos(\theta/2) \ket{+1} + \sin(\theta/2) \ket{-1}$, where $\theta$  represents the area of the pulse. (5) A magnetic field gradient is applied. The dipole force pushes the $m_S = -1$ and $m_S = +1$ states in opposite directions, while the diamagnetic force simultaneously attracts them toward the zero-field region. (6) When the two states return to the original horizontal position, the horizontal velocities of the two states also decrease to zero. At this moment, the magnetic field gradient is turned off, and a microwave Raman pulse with an area of $\pi-\theta$ is applied to induce interference. (7) A probe beam is applied to detect the state of the NV center. (8) The diamond crystal is captured on a conveyor belt and returned to the top to repeat the sequence.  Given that it would be exceedingly difficult to prepare multiple diamond crystals with identical masses and properties, it is essential to use the same crystal repeatedly.

For a terrestrial implementation of this scheme, the largest value of the interrogation time would be limited by the height of the vacuum chamber. As such, the interrogation time is set to $\tau = \SI{500}{ms}$, which corresponds to a free-fall distance of $\SI{1.2}{m}$.  As noted earlier, while a much larger drop distance can be realized in principle, the need for cryogenic cooling of the apparatus would make it impractical. For this interrogation time, the oscillating angular frequency $\omega = 2\pi/\tau = (2\pi)(\SI{2}{Hz})$, which implies $\beta \approx \SI{180}{T.m^{-1}}$. For this configuration, the magnetic field gradient is given by $\beta = \mu_0I/2\pi d^2$, where $d$ is the wire spacing. For $d=\SI{50}{\text{\textmu} m}$, the current is calculated to be \SI{2.3}{A}. Requiring $a = 2R$ ($r = 8R$) yields
\begin{equation}
    \left(\frac{3}{4\pi R^3}\right)\frac{g \mu_B \mu_0}{\chi \beta} = 2R
\label{a=2R}
\end{equation}
where $R$ is the radius of the diamond and $r$ the maximum distance between the two arms. The solution to Eq.~\eqref{a=2R} is given by
\begin{equation}
    R = \left(\frac{3 g \mu_B \mu_0}{8\pi \chi \beta}\right)^{1/4} \approx \SI{160}{nm}
\end{equation}
which corresponds to a mass of \SI{6.5e-17}{kg}. As shown in Appendix A, while technically challenging, there is no fundamental limit preventing this system, consisting of the diamond host and the color center, from achieving a coherence time of \SI{10}{s} at a temperature of \SI{4}{K} and a pressure of \SI{1.2e-14}{mbar}.

\section{Application to testing the Schr\"odinger-Newton equation}

We next illustrate the application of the SG-MZI to tests of the SNE. The SNE for the wavefunction  $\ket{\psi}$ of the center-of-mass of the diamond can be expressed as
\begin{equation}
    i \hbar \partial_t \ket{\psi} = -\frac{\hbar^2}{2m} \nabla^2 \ket{\psi} + V \ket{\psi} + \Phi \ket{\psi}
\end{equation}
where $V$ is the effective magnetic potential and $\Phi$ is the gravitational self energy, determined 
%the gravitational potential energy density is determined 
by the Poisson equation
\begin{equation}
    \nabla^2 \Phi = G m^2 \int d\mathbf{x'}\abs{\ip{\mathbf{x'}}{\psi}}^2 \rho(\mathbf{x} - \mathbf{x'}).
    \label{Poisson}
\end{equation}
The right side of Eq.~\eqref{Poisson} is the convolution between the probability distribution $\abs{\ip{\mathbf{x'}}{\psi}}^2$ for the center-of-mass of the diamond sphere, and the intrinsic mass density of the diamond 
%distribution
$\rho(\mathbf{x} - \mathbf{x'})$.  In this formulation of the SNE, we have ignored the effect of retardation~\cite{bahrami2014schrodinger} which is negligible for the MZI scheme proposed here. Note that applying Refs.~\cite{kaplan2022causal,howl2021non} to the SG-MZI would lead to the same equation. 
%The microwave pulse rotates between $|+1\rangle$ and $|-1\rangle$ while preserving $\psi_\pm(\mathbf{x})$. 

Initially, the diamond is prepared in the state
\begin{equation}
    \qty(\cos\frac{\theta}{2} \ket{+1} + \sin\frac{\theta}{2} \ket{-1}) \otimes \int d^3\mathbf{x}\,\psi_0(\mathbf{x}) \ket{\mathbf{x}}
\end{equation}
with $\theta$ determined by the area of the microwave pulse, which acts only on the NV center without affecting the spatial wavefunction. It is shown in Appendix B that the gravitation-induced phase shift between the two arms in the limit $r\gg R$ can be approximated by
\begin{equation}
    \phi \approx \frac{6 G m^2 \tau}{5 \hbar R} \cos\theta \approx 0.0098 \cos\theta
    \label{phase}
\end{equation}
Of course, if gravity is assumed to behave quantum mechanically, $\phi$ would not depend on $\theta$, because the two states would be considered to belong to alternate realities. Therefore, by measuring the phase shift versus $\theta$, the validity of the SNE can be tested. Experimentally, $\theta$ can be adjusted by the duration of the first Raman microwave pulse. (The duration of the last Raman microwave pulse is also adjusted accordingly.)

\begin{figure}[htb!]
    \centering
    \includegraphics[width=0.7\linewidth]{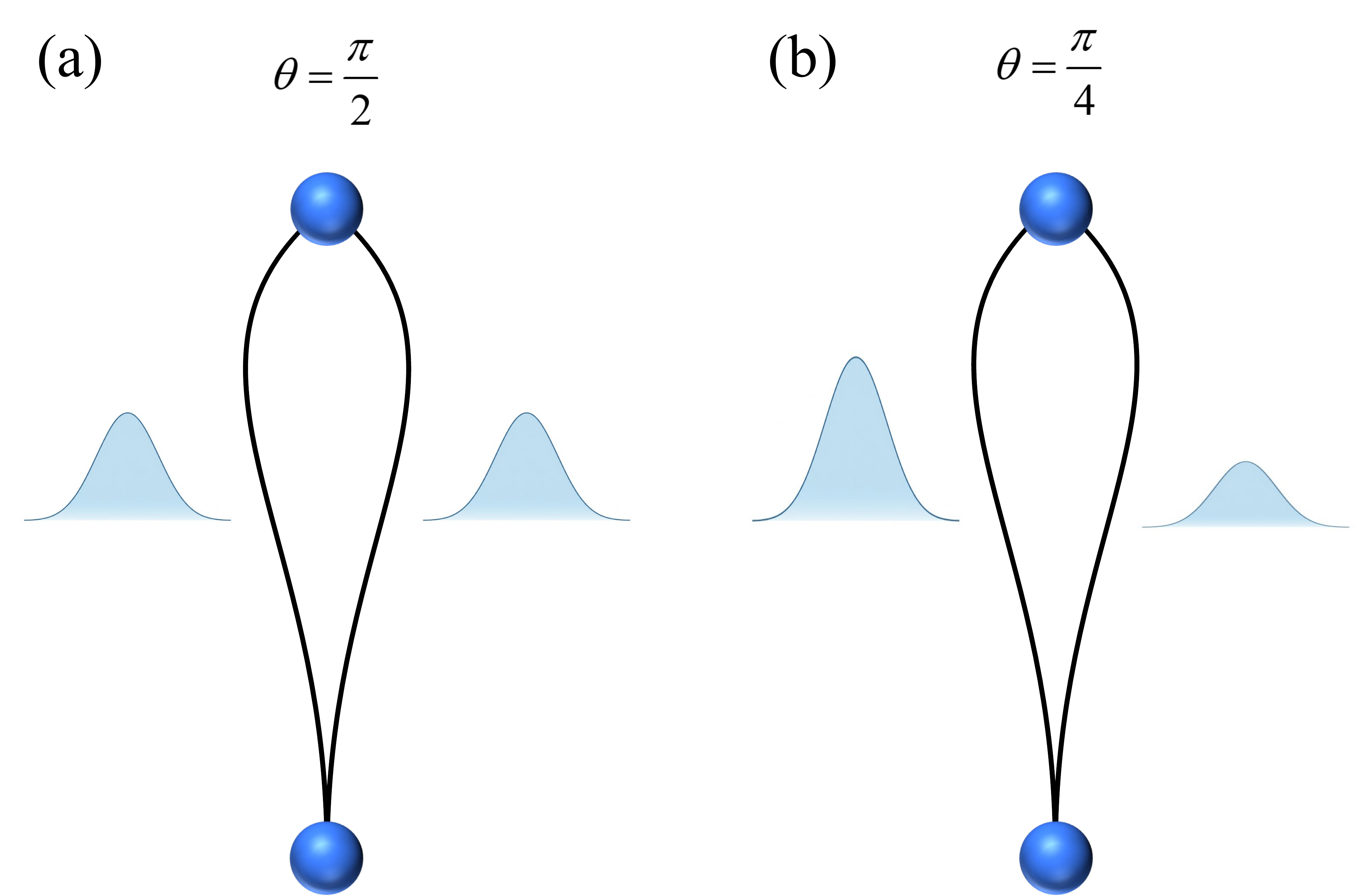}
    \caption{The weights of the two arms of the MZI for (a) $\theta = \pi/2$ and (b) $\pi/4$. For $\theta = \pi/2$, the splitting ratio is 50:50 and the gravitational phase shift given by the Schr\"odinger-Newton equation (SNE) is zero. For $\pi/4$, the splitting ratio deviates from 50:50, and the gravitation induces a phase shift according to the SNE.}
    \label{fig:unbalanced}
\end{figure} 

\begin{figure}[htb!]
    \centering
    \includegraphics[width=0.7\linewidth]{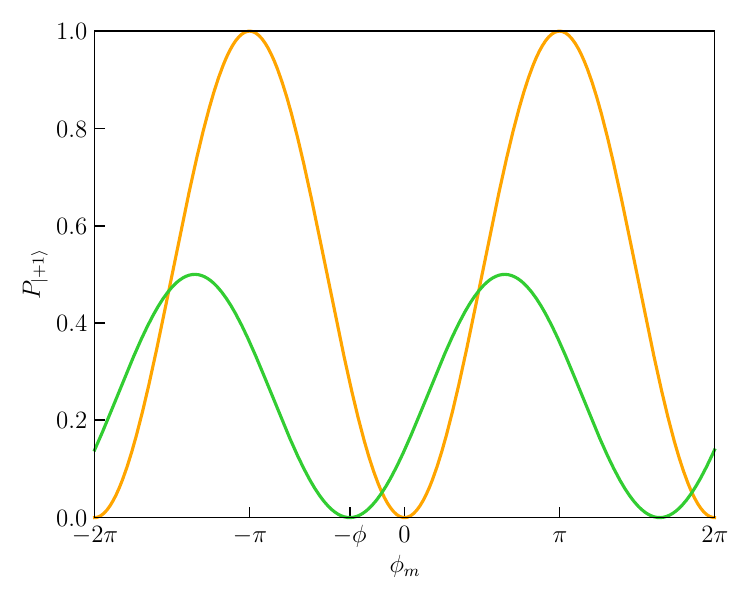}
    \caption{Schematic plot of the signal, which is the population of the $m_S = +1$ state, as a function of $\phi_m$, a phase shift introduced by phase modulation of the last microwave pulse, for $\theta = \pi/2$ (orange), and $\theta = \pi/4$ (green). The gravitational phase shift $\phi$ is not plotted to scale.}
    \label{fig:P-phi}
\end{figure}

The signal, which is the population of the $m_S = +1$ state, is found to be
\begin{equation}
    P_{m_S = +1} = \frac{1}{2}\qty[1 - (\cos\theta)^2 - (\sin\theta)^2 \cos(\phi + \phi_m)]
\end{equation}
where the expression for $\phi$ is given in Eq.~\eqref{phase} and $\phi_m$ is the additional phase introduced by phase modulation in the last microwave pulse. Figure\,\ref{fig:P-phi} is a schematic plot (with the gravitational phase shift not plotted to scale) of the signal as a function of $\phi$ for $\theta = \pi/2$ (orange) and $\pi/4$ (green). The gravitational phase shift manifests as a horizontal displacement of the Ramsey fringes. Practically, measuring this phase shift does not require scanning the full fringe over $\phi_m$. Instead, a differential measurement at $\phi_m = \pm \pi/2$ directly reveals both its magnitude and sign. A null signal indicates zero phase shift, thereby falsifying the SNE.

Given that the phase shift for the parameters considered here  is on the order of 0.01, $10^4$ shots of measurement are needed to resolve the signal. If one shot takes 10 s then the duration of the experiment would be on the order of $\SI{e5}{s}$ (approximately 28~hours). It should also be noted that the sign of the phase shift can be reversed by employing any one of three approaches: (1) set the value of $\theta $ to $3\pi/4$, (2) initially prepare the NV center in the $m_S = -1$ state, or (3) reverse the sign of the magnetic field gradient. Observing a reversal of the phase shift would be important to ensure that the shift indeed results from the gravitational self-energy, and not a systematic imperfection. Note that the plane of the MZI can be oriented in a manner that eliminates any shift of the fringes due to the Sagnac effect (discussed in the next Section) caused by the rotation of the Earth. Alternatively, any shift caused by Earth's rotation is assumed to be accounted for in defining the position corresponding to $\phi_m=0$.

For a space-borne version of the experiment, the interrogation time can be potentially about \SI{10}{s}, which is the decoherence time achievable at a pressure of \SI{1.2e-14}{mbar} and a temperature of \SI{4}{K}, as shown in Appendix B. As an added benefit, this version would not require a conveyor belt to reload the particle in a diamagnetic trap and cool its center-of-mass after each iteration. The particle will remain in the same location (with respect to the spacecraft), and the SG-MZI squence would be repeated after resetting the internal state of the NV center. As shown earlier, $\beta \propto R^{-4}$ and $\tau \propto 1/\beta$, implying $R \propto \tau^{1/4}$. Combining the relation with $\phi \propto m^2/R \propto R^5$ yields the gravitational phase shift $\phi \propto \tau^{5/4}$. Therefore, by increasing the interrogation time from \SI{500}{ms} to \SI{10}{s}, the phase shift is magnified by a factor of $20^{5/4} \approx 42$, which can be resolved with only a few iterations. Consequently, this scheme is  more robust to long-term drifts of the system than the terrestrial scheme.

\section{Application to rotation sensing}

The underlying principle of rotation sensing based on a matter-wave MZI is the Sagnac effect. The Sagnac phase shift is given by
\begin{equation}
    \phi = \frac{2 m \Omega A}{\hbar}
    \label{Sagnac}
\end{equation}
where $\Omega$ is the component of  the angular velocity that is perpendicular to the plane of the MZI, $m$ is the mass of the particle, and  $A$ is the area enclosed by the two arms of the MZI.  Here, we have assumed that the MZI is operated with a 50:50 splitting ratio, corresponding to  $\theta=\pi/2$ , so that there is no SNE induced phase shift. Similar to the case discussed above, a differential measurement at $\phi_m=\pm \pi/2$ yields the magnitude and sign of the rotation-induced phase shift.

The standard quantum limit (SQL) of the sensitivity is dictated by the quantum projection noise. The SQL-dictated phase uncertainty is given by $\Delta\phi = N^{-1/2}$, where $N$ is the number of the interrogated particles (which is unity for the SG-MZI proposed here). As such, the minimum measurable rotation rate is given by
\begin{equation}
    \Delta\Omega = \frac{\hbar \Delta\phi} {2 m A} = \frac{\hbar}{2 m A \sqrt{N}}
    \label{MinRR}
\end{equation}
This expression gives the theoretical measurement uncertainty of the rotation rate for one shot. However, practically, the rotation rate cannot be inferred from the binary outcome of a single shot ($m_S=+1$ or $m=-1$). Therefore, an integration time longer than the duration of several shots is needed to determine the rotation rate. The ultimate measurement uncertainty is the single-shot uncertainty divided by $\sqrt{n}$, where $n$ is the number of shots within the integration time.

For a compact gyroscope, the area $A$ cannot be made very large. Therefore, increasing the mass of the employed particles is an important approach to enhance the sensitivity of rotation sensing. The mass of the diamond sphere is $\SI{6.5e-17}{kg}$, while the mass of a $^{87}$Rb atom is only $\SI{1.4e-25}{kg}$.  Even if \SI{e6}{} atoms are interrogated and the enclosed area is \SI{e3}{} times as large, the sensitivity of such an atomic MZI gyroscope would still be lower by a factor of approximately 460 than the mesoscopic-particle gyroscope employing a single diamond sphere.

The quantitative measurement precision of the mesoscopic-particle gyroscope is determined as follows. The area is calculated to be
\begin{equation}
    A = 2 \int_0^\tau a (1 - \cos\omega t)\ d \qty(\frac{1}{2}gt^2) = ag\tau^2 \approx \SI{8.1e-7}{m^2}
    \label{area}
\end{equation}
For comparison, the record for the largest Sagnac area in an atom interferometer is about \SI{1.1e-3}{m^{-2}}~\cite{savoie2018interleaved}. The minimum measurable rotation rate for a single iteration of the experiment according to Eq.~\eqref{MinRR} is calculated to be $\Delta\Omega = \SI{9.9e-13}{rad.s^{-1}}$. Assuming one shot of the measurement takes \SI{10}{s}, the corresponding standard uncertainty normalized to a unit bandwidth is approximately \SI{3.1e-12}{rad.s^{-1}.Hz^{-1/2}}. The record for the lowest normalized standard uncertainty of rotation measurement using matter-wave interferometers is about \SI{3e-10}{rad.s^{-1}.Hz^{-1/2}}~\cite{savoie2018interleaved}. The mesoscopic SG-MZI we propose here can ideally achieve a  measurement precision about two orders of magnitude higher than the record with a much smaller Sagnac area. It should be noted that our choice of the experimental parameters for the SG-MZI has been dictated by assuming that the drop distance is limited to \SI{1.2}{m}. The sensitivity can be further enhanced by increasing the height of the free-fall distance.  However, this would be difficult to realize due to the requirement that the whole apparatus must be operated in a cryogenic chamber, as noted earlier.

\section{Conclusion}

In summary, we have proposed an MZI based on coherent SG splitting (SG-MZI) of a mesoscopic particle, establishing a versatile platform that bridges foundational quantum mechanics, semiclassical gravity, and high-precision metrology. By utilizing controlled magnetic field gradients instead of free-space expansion or optical diffraction, this approach effectively bypasses the critical scalability and decoherence challenges typically associated with increasing particle mass.

On the fundamental front, we have demonstrated the feasibility of utilizing this mesoscopic SG interferometer to test the SNE. We have identified experimentally feasible conditions under which the SNE-induced phase shift for each iteration of a terrestrial version of the SG-MZI would reach a value of the order of 0.01, which can be resolved with $10^4$ iterations. We have also shown that for a space-borne version of the SG-MZI, the phase shift can be magnified by a factor of 42, which can be resolved with a few iterations. On the practical front, we have shown that when the terrestrial version of the SG-MZI is operated in the balanced mode, it can function as a gyroscope that would enhance the measurement precision by nearly two orders of magnitude upon the best atom interferometric gyroscope.

The technical demands for achieving such large spatial superpositions with mesoscopic masses remain highly challenging, particularly regarding magnetic field shielding~\cite{narasimha2025magnetic}, initial state cooling, maintaining adequate control over the nanodiamond rotation and orientation of the NV-center~\cite{stickler2021quantum, japha2023quantum}, and the wave packet dynamics of the nanodiamond throughout the protocol to prevent dephasing or loss of contrast~\cite{xiang2026magnetic}.  Nonetheless, the dual-purpose capabilities demonstrated in this work provide a compelling incentive for its realization. Ultimately, this scalable SG architecture opens up a promising frontier for exploring the macroscopic limits of quantum mechanics and advancing next-generation quantum technologies.

\section*{Acknowledgement}

This work is supported by the W. M. Keck Foundation (AWD00002837), the Simons Foundation (568762), and the U.S. Army Research Office (W911NF-20-2-0076). D.M. is supported by the JSPS Overseas Research Fellowships. A.G. also acknowledges support from the Gordon and Betty Moore Foundation Grant GBMF12328, the Alfred P. Sloan Foundation Grant G-2023-21130, NSF Grants PHY-2409472 and PHY-2111544 and DARPA Grant HR00112490433 .

\printbibliography

\section*{End Matter}

\setcounter{equation}{0}
\renewcommand{\theequation}{A\arabic{equation}}

\textit{Appendix A: Decoherence analysis}---In order to observe the interference signal with high fidelity, the coherence time for the superposition of the two arms of the SG-MZI must exceed the interrogation time. Here, the total quantum coherence comprises two distinct contributions: the coherence of the internal NV center and the coherence associated with the host diamond lattice. The coherence time of the internal NV center has been demonstrated to be as long as \SI{11.2}{s}~\cite{yamamoto2026ten}. To achieve this coherence time, dynamical decoupling is employed to suppress the effects of magnetic noise from surrounding \ce{^{13}C} nuclear spins, paramagnetic defects, and ambient AC fields, as well as electric-field fluctuations from charge traps. However, these are not fundamental decoherence mechanisms but rather technical imperfections that can in principle be solved by improved isotopic and chemical purification and better electromagnetic shielding.

The host diamond exhibits several decoherence mechanisms originating from engineering imperfections, such as the wavepacket spatial and rotational mismatch (the Humpty-Dumpty effect), tilt-induced coupling, and fluctuation of the magnetic field~\cite{englert1988spin, schwinger1988spin, scully1989spin, narasimha2025magnetic}. Fundamentally, the primary environmental decoherence mechanisms stem from collisions with background gas particles and blackbody radiation, with the blackbody radiation entering through three distinct processes: scattering, emission, and absorption.  

As shown in Ref.~\cite{schut2025expression}, in the limit where $r$ is much greater than the de Broglie wavelength of the background particles, the collision-induced decoherence rate is given by
\begin{equation}
    \Gamma_c = 2 n_V R^2 \sqrt{\frac{2\pi k_B T_p}{m_p}}
\end{equation}
where $n_V$ is the mean number of  background particles per unit volume, $k_B$ is the Boltzmann constant, $T_p$ is the temperature of the background particles, and $m_p$ is the mean mass of the background particles. Setting $T_p = \SI{4}{K}$,  $m_p \approx \SI{29}{u}$  and  $\Gamma_c = \SI{0.1}{s^{-1}}$ yields $n_V \approx \SI{2.2e10}{m^{-3}}$, corresponding to a gas pressure of $n_V k_B T \approx \SI{1.2e-12}{Pa} = \SI{1.2e-14}{mbar}$. This level of vacuum is achievable in a cryogenic chamber cooled  to a temperature of \SI{4}{K}~\cite{gabrielse1990thousandfold}.

For the conditions specified above, the vacuum chamber works as a radiation shield~\cite{hassan2025cryogenic} and the diamond is only exposed to blackbody radiation at \SI{4}{K}. As shown in Ref.~\cite[Eq.\,(28)]{romero2011quantum}, the rate of the scattering-induced decoherence is given by
\begin{equation}
    \Gamma_s \approx 1.1 \times 10^4 c R^6 r^2 \left(\frac{k_B T_e}{\hbar c}\right)^9 \qty[\text{Re}\qty(\frac{\epsilon - 1}{\epsilon + 2})]^2 \approx \SI{6.5e-12}{s^{-1}}
    \label{blackbody scattering}
\end{equation}
where $T_e$ is the environment temperature, which is the temperature of the vacuum chamber (\SI{4}{K}) in this case, $\hbar$ is the reduced Planck constant, $c$ is the speed of light in vacuum, and $\epsilon \approx 5.7 + 0.01i$ is the relative electric permittivity of diamond. As shown in Ref.~\cite[Eq.\,(29)]{romero2011quantum}, the rate of the absorption-induced decoherence is given by
\begin{equation}
    \Gamma_a = \frac{16\pi^5 c R^3 r^2}{189} \left(\frac{k_B T_e}{\hbar c}\right)^6 \text{Im}\left(\frac{\epsilon - 1}{\epsilon + 2}\right) \approx \SI{8.8e-7}{s^{-1}}
    \label{blackbody absorption}
\end{equation}
The rate of the emission-induced decoherence also follows Eq.~\eqref{blackbody absorption} except that $T_e$ is replaced by the temperature of the diamond, which is also \SI{4}{K} in the proposed experiment. Eqs.~\eqref{blackbody scattering} and \eqref{blackbody absorption} indicate that if the diamond and the vacuum chamber are both cooled to \SI{4}{K}, the effect of blackbody radiation is negligible, and decoherence is dominated by collisions with background particles. As noted above, conditions permitting a coherence time of about \SI{10}{s} can be achieved with a cryogenic vacuum chamber at a pressure of \SI{1.2e-14}{mbar}.

\vspace{\baselineskip}
\noindent\textit{Appendix B: Derivation of the gravitational phase shift}---Initially, the diamond is prepared in the state
\begin{equation}
    \qty(\cos\frac{\theta}{2} \ket{+1} + \sin\frac{\theta}{2} \ket{-1}) \otimes \int d^3\mathbf{x}\,\psi_0(\mathbf{x}) \ket{\mathbf{x}}
\end{equation}
with $\theta$ determined by the area of the microwave pulse, which acts only on the NV center without affecting the spatial wavefunction. The subsequent evolution of the two components will start to differ. While the spin-dependent $V$ will drive them to evolve along different trajectories, the position-dependent $\Phi$ will add different phases to them. Here the state vector $\ket{\psi}$ is the sum of two components with opposite effective spins:
\begin{equation}
    \ket{\psi} = \cos\frac{\theta}{2} \ket{+1} \otimes\int d^3\mathbf{x}\, \psi_{+1}  (\mathbf{x}) \ket{\mathbf{x}} + \sin\frac{\theta}{2} \ket{-1} \otimes \int d^3\mathbf{x}\, \psi_{-1}(\mathbf{x}) \ket{\mathbf{x}} 
\end{equation}
where $\psi_{\pm 1}(\mathbf{x})$ is the spatial wavefunctions corresponding to $\ket{\pm1}$. Note that the potential $V$ is quadratic in $\mathbf{x}$ but spin-dependent, while $\Phi$ is only a function of $\mathbf{x}$. Since the extent of the wavepacket is much smaller than the intrinsic size of the diamond sphere, as far as $\Phi$ is concerned, each $\psi_{\pm 1}$ can be %$\ip{\mathbf{x'}}{\psi}$ can be a
approximated by a 
%sum of two 
delta function, located at the classical trajectory of the corresponding component. Under this approximation, the gravitational potential energy densities $\Phi$ at the locations of $\ket{\pm 1}$ are given by
%The mass distribution that determines $\Phi$ depends on the splitting ratio of the quantum superposition state produced by the first microwave pulse. Different mass distributions result in different gravitation-induced phase shifts. 
%Therefore, the phase shift for the state $\cos(\theta/2) \ket{+1} + \sin(\theta/2) \ket{-1}$ will depend on $\theta$ , which represents the area of the first microwave pulse.
%We next show the explicit calculation of the phase shift. The energy density $\Phi$ at the position of the $\ket{+1}$ and $\ket{-1}$ states can be expressed as
\begin{align}
    \Phi_{+1} &= \qty(\cos\frac{\theta}{2})^2 \frac{6 G m^2}{5R} + \qty(\sin\frac{\theta}{2})^2 \frac{G m^2}{R} f(r_0) \\
    \Phi_{-1} &= \qty(\sin\frac{\theta}{2})^2 \frac{6 G m^2}{5R} + \qty(\cos\frac{\theta}{2})^2 \frac{G m^2}{R} f(r_0)
\end{align}
where, in each equation,  the first term on the right side is the contribution of the self-energy and the second term is the mutual energy. According to Ref.~\cite[Eq.\,(80)]{colin2014can}, the polynomial $f(r_0)$ associated with the mutual energy between two uniform spheres that either overlap or are completely separated takes the form of
\begin{equation}
    f(r_0) =
    \begin{cases}
        \frac{6}{5} - \frac{1}{2} r_0^2 + \frac{3}{16} r_0^3 - \frac{1}{160} r_0^5 & r_0 \leq 2 \\
        r_0^{-1} & r_0 >2
    \end{cases}
\end{equation}
where $r_0 \equiv r / R$.

The expressions for the self-energy and the mutual-energy shown above assume that the mass is distributed uniformly throughout the volume of the diamond sphere of radius $R$. For an SG-MZI based on a single atom, the relevant value of $R$ would instead be determined by the spatial width of its center-of-mass wavefunction, which is in general considerably larger than the intrinsic radius of the nucleus. For a mesoscopic particle such as the one considered here, three distinct length scales must be accounted for: (1) the radius of the carbon nucleus (about \SI{2.3}{fm}), where the atomic mass is concentrated, (2) the zero-point spatial spread of the wavefunction of each nucleus within the crystal lattice (about \SI{3.5}{pm} based on the Einstein model), and (3) the spatial spread of the overall center-of-mass wavefunction of the diamond, which is much smaller than the radius of the sphere. As discussed in detail in Ref.~\cite[Secs. V(C) and VIII(B)]{hatifi2020revealing}, for a mesoscopic object such as the one considered here, the gravitational self-energy and mutual energy obtained from the discrete lattice model agree closely with those from the uniform-sphere approximation.

The gravitation-induced phase shift between the two arms can be approximated by
\begin{equation}
    \begin{split}
        \phi &= \frac{\Phi_{+1} - \Phi_{-1}}{\hbar} \tau = \qty[\left(\cos\frac{\theta}{2}\right)^2 - \left(\sin\frac{\theta}{2}\right)^2] \qty[\frac{6 G m^2}{5R} - \frac{G m^2}{R} f(r_0)] \frac{\tau}{\hbar} \\
        &= \frac{G m^2 \tau}{\hbar R}\qty[\frac{6}{5} - f(r_0)] \cos\theta \underset{r_0 \gg 1}{\approx} \frac{6 G m^2 \tau}{5 \hbar R} \cos\theta \approx 0.0098 \cos\theta
    \end{split}
    \label{phase appendix}
\end{equation}
The last step of Eq.~\eqref{phase appendix} relies on the fact that for $r_0 \gg 1$, the contribution of the self-energy dominates.

\end{document}